\documentclass[sigconf]{acmart}

\AtBeginDocument{}
\authorsaddresses{}
\usepackage{booktabs}
\usepackage{tabularx}
\usepackage{array}
\usepackage[utf8]{inputenc}

\copyrightyear{2027}
\acmYear{2027}
\setcopyright{cc}
\setcctype{by}
\acmConference[CHI EA '27]{Proceedings of the Extended Abstracts of the 2027 CHI Conference on Human Factors in Computing Systems}{May 10--14, 2027}{Pittsburgh, PA, USA}
\acmBooktitle{Proceedings of the Extended Abstracts of the 2027 CHI Conference on Human Factors in Computing Systems (CHI EA '27), May 10--14, 2027, Pittsburgh, PA, USA}
\acmDOI{10.1145/3856832.3871926}
\acmISBN{979-8-4007-3073-3/2027/05}

\begin{document}
\raggedbottom

\title[Embedding Human Spatial Experience in Architectural Design Tools]{Embedding Human Spatial Experience in Architectural Design Tools: An HCI Bridging Lens across Cognitive Science, Neuroscience, AI and Design}

\author{Esen K. Tütüncü}
\orcid{0000-0002-0050-0908}
\authornote{Both authors contributed equally to this research.}
\affiliation{%
  \institution{Autodesk Research}
  \city{New York}
  \state{New York}
  \country{USA}}
\correspondingauthor
\email{esen.tutuncu@autodesk.com}

\author{Yang Chen Lin}
\authornotemark[1]
\orcid{0000-0002-2477-4110}
\affiliation{%
  \department{Department of Computer Science}
  \institution{National Tsing Hua University}
  \city{Hsinchu}
  \country{Taiwan}}
\email{yangchenlin@gapp.nthu.edu.tw}

\author{Lara Gregorians}
\orcid{0000-0002-2516-8112}
\affiliation{%
  \institution{Singapore-ETH Centre}
  \city{Singapore}
  \country{Singapore}}
\email{lara.gregorians@sec.ethz.ch}

\author{Nayeon Kim}
\orcid{0000-0002-3567-5708}
\affiliation{%
  \department{Spatial Design and Consumer Studies}
  \institution{The Catholic University of Korea}
  \city{Bucheon}
  \state{Gyeonggi-do}
  \country{Republic of Korea}}
\email{ny.kim@catholic.ac.kr}

\author{Yuqin Zhong}
\orcid{0009-0009-6921-7500}
\affiliation{%
  \department{Future Cities Lab Global}
  \institution{Singapore-ETH Centre}
  \city{Singapore}
  \country{Singapore}}
\affiliation{%
  \department{Chair of Cognitive Science}
  \institution{ETH Zurich}
  \city{Zurich}
  \country{Switzerland}}
\email{yuqin.zhong@sec.ethz.ch}

\author{Bon Adriel Aseniero}
\orcid{0000-0002-2369-7803}
\affiliation{%
  \institution{Autodesk Research}
  \city{Toronto}
  \state{Ontario}
  \country{Canada}}
\email{bon.aseniero@autodesk.com}

\author{Dagmara Szkurlat}
\orcid{0009-0003-5966-2359}
\affiliation{%
  \institution{Autodesk Research}
  \city{London}
  \country{United Kingdom}}
\email{dagmara.szkurlat@autodesk.com}

\author{Kean Walmsley}
\orcid{0009-0008-3414-5765}
\affiliation{%
  \institution{Autodesk Research}
  \city{Marin-Epagnier}
  \country{Switzerland}}
\email{kean.walmsley@autodesk.com}
  
\author{Panos Mavros}
\orcid{0000-0002-3027-3072}  
\affiliation{%
  \department{i3 (CNRS UMR 9217), Departement of Social and Economic Sciences}
  \institution{Telecom Paris, Institut Polytechnique de Paris}
  \city{Palaiseau}
  \country{France}}
\email{panos.mavros@telecom-paris.fr}  

\renewcommand{\shortauthors}{}

\begin{abstract}
Architectural design shapes human spatial experience: how people perceive, navigate, feel, and act in built environments. Yet design tools, including increasingly capable AI systems, mostly evaluate geometry and physical performance rather than human experience. Relevant knowledge exists across cognitive science, neuroscience, environmental psychology, design computing, architectural practice, and HCI, but these communities differ in how they define experience, produce evidence, and translate it into design decisions. This workshop brings them together, using HCI as a bridging lens: its focus on people, interaction, and situated decisions can connect experiential evidence with design needs and tool interactions. Participants will identify concrete design questions at these intersections, explore how experience-informed tools and workflows can help designers and occupants voice concerns, interpret evidence, and compare alternatives, and build a shared research agenda. Outcomes include a research roadmap, collaboration pathways, and a shared vocabulary across communities.
\end{abstract}

\keywords{architectural design tools, design workflows, human spatial experience, human-centered AI, human-building interaction}

\ccsdesc[500]{Human-centered computing~Interactive systems and tools}

\maketitle

\section{Motivation}

A building exists as a proposal only briefly; once inhabited, it becomes part of the fabric of everyday life. Design choices directly shape human experience, so designers must make decisions with lasting consequences for those who occupy and experience these spaces. For example, hospital views and natural environments can support recovery and well-being \cite{ulrich1984window,kaplan1995restorative,jung2023hospital}, and spatial features can affect emotion, judgment, and navigation \cite{gregorians2022architectural,coburn2020architectural,gathmorad2021visibility,kim2025ceiling}. But making these design decisions is not always straightforward. Consider a hospital entrance: greater visibility may support user wayfinding, but reduce privacy for people waiting nearby. Designers must negotiate such consequences long before a space is occupied, often for people who are not yet known and whose needs may be hard to state in advance. The challenge is therefore not simply to predict whether people will ``like'' a proposal, but to help designers interpret relevant evidence, examine how design choices support or hinder different needs, and help occupants express what matters.

This workshop focuses on the potential of architectural design tools and workflows, including AI-aided ones, that consider human spatial experience: how people perceive, understand, feel, and act within built environments. Our central question is: \emph{how can such tools help designers translate knowledge of spatial experience into design decisions, while keeping its evidence, assumptions, uncertainty, and limitations open to inspection?}

\subsection{Why Now: From Generating Form to Shaping Experience}

Across design computing, recent systems have been able to generate floor plans from graphs \cite{hu2020graph2plan}, plan layouts from language \cite{feng2023layoutgpt}, compose scenes around human activity \cite{savva2016pigraphs}, generate three-dimensional environments for embodied AI agents \cite{yang2024holodeck}, support iterative interior exploration \cite{wang2024roomdreaming}, and drive editable building information models from language \cite{du2024text2bim}. These systems expand how spatial proposals can be represented, generated, and modified. In parallel, buildings have increasingly been instrumented with sensors that monitor physical conditions such as indoor air quality, temperature, and occupancy, and these data increasingly feed into the simulation of daylight, ventilation, and pedestrian circulation~\cite{jia2019iot}. However, these simulations and evaluations largely focus on movement, satisfaction, physical performance, visual plausibility, design-task support, or agent performance; these criteria alone do not establish how future occupants will understand or experience the resulting environment. Consequently, recent work frames architectural AI as a collaboration spanning design stages, information exchange, and designer control rather than automatic generation alone \cite{fattahitabasi2026humanai}. Practitioner demonstrations already connect general-purpose AI agents to Blender, SketchUp, and Revit, and are able to turn text, images, or drawings into editable 3D models, yet these tools rarely consider how the resulting spaces will be experienced. As AI gains greater capacity to act on architectural representations, an urgent question arises: what experiential priorities should guide its actions, and who can inspect or change them?

HCI provides early foundations for answering this question. Experiential Views and related work investigate AI-supported evaluation of designed spaces \cite{aseniero2024experiential,guz2025quantifying}; AIDED examines how representations of client experience shape co-design processes between the designer and AI \cite{lin2026aided}; and the design-to-dwelling agenda connects design intentions with lived experience \cite{lin2025design}. Studies of AI-supported creative work further show that designers need support both to co-create with AI and to reflect on their own goals and processes \cite{gmeiner2023cocreate,gmeiner2025metacognitive}. What remains unresolved is how experiential knowledge can enter a workflow, remain interpretable and contestable as a proposal changes, and inform action without being reduced to an opaque score.

\subsection{The Translation Gap}

Knowledge of spatial experience is both rich and heterogeneous. Environmental neuroscience, mobile brain/body imaging, spatial cognition and neuroarchitecture relate environments to brain processes, movement, and behavior \cite{berman2019environmental,gramann2011cognition,djebbara2019affordances,mavros2022mobileeeg,kim2026biophilia,kim2025gaze}. Yet real-world validation remains limited, and behavioral, physiological, and self-reported evidence can be difficult to integrate \cite{nunezavila2026neuroscience,jacobs2021measurement}. A physiological response, a reported preference, and successful navigation address different facets of experience; disagreement among them calls for interpretation rather than one measure overriding the others. Spatial-cognition research likewise suggests that people often do not hold a complete, map-like representation of a space with accurate distances and angles. Instead, spatial knowledge can be fragmentary, assembled from landmarks, routes, and the connections between places, and its use is shaped by navigational goals \cite{tversky1993maps,peer2021structuring,spiers2006thoughts,epstein2017cognitive}. Research on legibility, spatial language, and drawing also shows how spatial configuration shapes wayfinding, how people communicate spatial relations, and how visual abstraction externalizes thought \cite{weisman1981legibility,landau1993what,fan2023drawing}. These insights matter for design, but they do not arrive as briefs, CAD objects, constraints, or editable alternatives. Visibility graphs, Architectural Cognition Cards, and recent research--practice frameworks demonstrate specific ways to narrow this gap \cite{turner2001isovists,mavros2022cards,gregorians2025bridging,gregorians2025industry,holscher2025architectural}. Work on pattern languages, reflective practice, and problem--solution co-evolution points to the same lesson from another angle: design knowledge becomes useful through interpretation and iteration, not a one-way transfer from evidence to solution \cite{alexander1977pattern,schoen1983reflective,dorst2001creativity}. The remaining challenge is to build interfaces and workflows through which heterogeneous evidence can inform situated decisions, and be questioned and revised, without concealing its scope or uncertainty.

\subsection{Why HCI?}

Consider the hospital entrance example introduced above. Research in spatial cognition, neuroscience, neuroarchitecture, and environmental psychology may explain how visibility, landmarks, crowding, or spatial configuration relate to navigation, stress, and perceived safety. Design computing, CAD, spatial AI, and 3D computer vision can operationalize spatial properties, simulate environmental conditions (such as daylight, airflow, and pedestrian movement), generate alternatives, and support their revision. Yet neither capability alone determines whether a designer should open a sightline, introduce a landmark, or preserve privacy instead; whose experience should guide that decision; how to negotiate conflicting needs; or how confidently evidence transfers to a particular building, population, and use context. The challenge is therefore not a one-way transfer of scientific findings into practice, but designing processes through which heterogeneous evidence becomes interpretable, contestable, and revisable.

HCI provides a bridging lens because this translation takes place through interactions among people, evidence, representations, and tools. It can investigate how an experiential concern such as ``a reassuring but private entrance'' becomes an editable design criterion; how designers move that criterion across a brief, sketch, plan, simulation, and generated model; how an AI system communicates the source, uncertainty, and scope of its recommendations; and how occupants and practitioners compare alternatives, challenge assumptions, and revise priorities. Human--AI interaction and participatory AI offer relevant foundations for making system capabilities, stakeholder influence, and intervention opportunities visible \cite{amershi2019guidelines,delgado2023participatory,bucinca2021trust}.

Human--Building Interaction has established buildings as an HCI concern and brought HCI methods into architectural projects and studies of human-scale spatial experience \cite{alavi2019hbi,becerikgerber2022tenquestions,verma2017spaceuse,paananen2021investigating}.  Related work has examined how inhabitants engage with sensed building data \cite{hasan2018livinglabs,krukar2024habitech}, how communities participate in urban modeling \cite{mueller2018citizen,noyman2019cityscopear}, and how occupants share control of adaptive architectural elements \cite{nguyen2024adaptive,balci2025subspaces,nguyen2024challenges}. Human-centered cognitive and physiological computing further contributes methods for examining embodied and internal states \cite{wilson2022cpi,mitrevska2025physiochi}. Yet sensing and simulation capture physical conditions more readily than how people experience them: a recent scoping review of human-experience research in sensor-equipped (``smart'') buildings finds this work fragmented across technical and experiential concerns~\cite{rao2025smartbuildings}. Our workshop extends this lineage upstream by focusing on the representations and interactions through which knowledge of spatial experience can enter architectural briefing, generation, comparison, and revision.

Designing built environments also creates distinctive HCI research problems. Design decisions involve occupants, designers, clients, engineers, and institutions whose priorities may conflict. Ideas move across language, diagrams, drawings, models, and immersive simulations, potentially losing their experiential rationale along the way. AI-supported recommendations can influence costly, long-lived physical environments, with many consequences becoming visible only after occupation. How these challenges and risks are communicated can shape downstream decisions and trust, positioning computational interfaces between evidence, human needs, and design decisions. Should a decision-support tool highlight or downplay the underlying computational uncertainty to facilitate more efficient evaluations? These conditions motivate HCI research to elicit tacit spatial needs, preserve intent across representations, support multi-stakeholder control and contestation, and connect early design decisions with post-occupancy evidence. HCI therefore serves not merely as a meeting point between disciplines, but as the field that can design and study how knowledge of human spatial experience becomes consequential design action.
\section{Organizers}

The organizing team spans HCI, AI, architecture, design computing, space syntax, cognitive neuroscience, and neuroarchitecture, across academia and industry, with experience organizing international workshops, studying human experience in built environments, and building AI-supported and XR design systems.

\textbf{Bon Adriel Aseniero}, Principal Research Scientist, Autodesk Research. Bon's work lies at the intersection of data visualization and human-centered design. Her research interests include exploring how delightful and engaging visualizations and emerging AI technologies can support designers in understanding human experiences and designing more sustainable and livable spaces. \textit{Role: review coordination.}

\textbf{Lara Gregorians}, Postdoctoral Researcher, Future Cities Lab Global, Singapore--ETH Centre. Lara's research focuses on empirically understanding how properties of the built environment impact cognition, behavior, and emotion, and explores how this research can be translated into design practice. She holds a PhD in Neuroarchitecture from UCL's Spatial Cognition Lab. \textit{Role: proposal editing, speaker liaison.}

\textbf{Nayeon Kim}, Assistant Professor, Department of Spatial Design and Consumer Studies, The Catholic University of Korea. Nayeon studies human--environment interaction and neuroarchitecture, using psychophysiological methods and VR to examine emotional, cognitive, and behavioral responses to architectural spaces. \textit{Role: review coordination.}

\textbf{Yang Chen Lin}, Graduate Student in Computer Science, National Tsing Hua University. Yang Chen works at the intersection of HCI and NeuroAI, studying spatial and design cognition and developing evidence-based design tools that bring human experience data into AI-assisted workflows. \textit{Role: co-lead organizer.}

\textbf{Panagiotis Mavros}, Associate Professor (Ma\^itre de Conf\'erences), Applied Psychology, Design and Digital Technologies, T\'el\'ecom Paris, Institut Polytechnique de Paris. His expertise is the use of psychophysiological methods to understand the interaction between people and their environment. His research interests lie in the translation of research findings into design methodologies through empirical and computational approaches. \textit{Role: review coordination.}

\textbf{Dagmara Szkurlat}, Senior Manager, Research Programs, Autodesk Research. Through her work Dagmara explores how emerging technologies can support more human-centered approaches to designing the built environment. \textit{Role: accessibility.}

\textbf{Esen K. T\"ut\"unc\"u}, Senior Research Scientist, Autodesk Research. Esen's research focuses on understanding and simulating how humans perceive spaces through a neuroscientific lens. Her main research interests are cognitive architectures and social virtual environment designs to evaluate the lived experience of the built environment. \textit{Role: co-lead organizer.}

\textbf{Kean Walmsley}, Director, Systems Design/Architecture Engineering, Autodesk Research. Kean co-leads Autodesk's research into simulating human behavior and experience of design. He has a background in software engineering and writes a popular blog. \textit{Role: social media outreach.}

\textbf{Yuqin Zhong}, PhD Student, Future Cities Lab Global, Singapore--ETH Centre. Yuqin's expertise lies in human-centered architectural research conducted in close collaboration with design practice, looking at design intent and how people navigate and experience buildings. \textit{Role: review coordination; social media outreach.}
\section{Goals and Expected Contributions}

The workshop pursues two connected goals, moving from concrete design questions to design support and then to collaborative research.

\paragraph{Goal 1: Connect design questions and cognitive neuroscientific research to tools and workflows informed by human experience.}
Participants will first identify concrete design questions that knowledge of spatial experience could help answer, such as how a hospital entrance can support wayfinding while preserving privacy, and the fields, evidence, and methods each needs. They will then turn these questions into tool and workflow scenarios, deciding what designers and occupants should be able to express, inspect, question, and change, and where AI support is or is not appropriate. The contribution will be a set of design questions linked to concrete requirements for experience-informed tools and workflows.

\paragraph{Goal 2: Build a cross-disciplinary vocabulary and collaboration pathways.}
Participants will identify frictions that arise when communities work together, such as differing definitions of experience, standards of evidence, or expectations of tools, and reflect on them to build a shared vocabulary. The contribution will be a community roadmap that unites these fronts through shared understanding of priority questions, open frictions, potential collaborations, shared datasets, evaluation methods, and publication opportunities. For the HCI community, this opens new problems in eliciting tacit needs, preserving intent across representations, and supporting multi-stakeholder control.
\section{Workshop Structure and Activities}

The workshop comprises two consecutive 90-minute in-person sessions with one break. Approximately 30 participants, including organizers and the invited speaker, will work in five interdisciplinary groups of five to seven. Each group, facilitated by an organizer, will include members from at least three participating disciplines. Session~1 establishes a shared problem space through invited talks, paper presentations, and a moderated discussion that identifies translation gaps and forms the groups. Session~2 turns those gaps into research topics and questions through a card-guided activity and roundtables. The format prioritizes cross-community collaboration over a sequence of paper presentations.

\subsection{Pre-Workshop Preparation}

We invite position papers (2--4 pages) or short papers (up to 6 pages) presenting research, design cases, methods, datasets, or critical perspectives. Each paper should identify a spatial-experience concern, the evidence or perspective it offers, and a question another community could help address. At least two organizers review each submission for relevance, discussion potential, and contribution to disciplinary diversity. We plan to accept about 15 papers; six will be selected for 5-minute presentations (three in Session~1, three in Session~2) for their complementary perspectives, not as a ranking. All accepted contributions inform the organizers' synthesis and the prompts for group work.

\subsection{How the Sessions Work}

Session~1 gathers shared working materials. A confirmed speaker brings expertise in neuroarchitecture and human experience design. They foreground different layers of the problem, from measurement and method to perception and embodied action, so the talks build a single coherent picture rather than a series of separate lectures. The paper presentations add complementary cases, and the moderated discussion lets participants from HCI, AI, design computing, and practice respond, producing a translation-gap map and interdisciplinary groups.

In Session~2, after the second part of paper presentations, the workshop participants move on to the main activity using Architectural Cognition Cards \cite{mavros2022cards}. The cards prompt the group to connect four elements: a spatial-experience concern and its stakeholders; relevant evidence and methods; a design stage or representation; and the human and AI roles involved. For example, a group might link wayfinding difficulties in a hospital atrium to eye-tracking evidence and a massing model, then decide where AI may propose changes and where occupants must sign off. Each group records one such tool or workflow direction, along with its uncertainties, conflicting needs, and an evaluation method. Groups then exchange and stress-test these directions before the roundtables surface frictions between communities and turn them into priority research questions. Reports preserve both proposed directions and unresolved disagreements rather than forcing premature consensus.

\begin{table}[t]
\centering
\small
\caption{Schedule for two 90-minute sessions with a 10-minute break.}
\label{tab:workshop-schedule}
\renewcommand{\arraystretch}{0.9}

\begin{tabularx}{\linewidth}{
  @{}>{\raggedright\arraybackslash}p{0.8in}X@{}
}
\toprule
\textbf{Duration} & \textbf{Activity} \\
\midrule

\multicolumn{2}{@{}l}{\textit{Session 1: Perspectives and translation gaps}} \\
10 min & Welcome and shared framing \\
30 min & Invited talk: Michal Gath-Morad (Cambridge) \\
20 min & Paper presentations (3 papers, 5 minutes each) \\
30 min & Moderated cross-community discussion \\

\addlinespace[3pt]
\midrule
Break \\
\midrule
\addlinespace[3pt]

\multicolumn{2}{@{}l}{\textit{Session 2: From gaps to a research agenda}} \\
15 min & Paper presentations (3 papers, 5 minutes each) \\
5 min  & Card walkthrough \\
20 min & Card-guided group activity \\
20 min & Frictions and research-agenda roundtables \\
20 min & Group reports and synthesis \\
10 min & Next steps and group photo \\
\bottomrule
\end{tabularx}
\end{table}
\section{Call for Participation}

\textbf{Embedding Human Spatial Experience in Architectural Design Tools: An HCI Bridging
Lens across Cognitive Science, Neuroscience, AI and Design}

How can architectural design tools account for how people perceive, navigate, feel, and act in built environments? Knowledge about this experience is spread across cognitive science, neuroscience, environmental psychology, design computing, architecture, AI, and HCI, yet rarely reaches the tools designers use. This workshop brings these communities together, using HCI as a bridging lens, to identify concrete design questions where their knowledge meets, explore how experience-informed tools and workflows could support designers and occupants, and build a shared research agenda.

We invite researchers and practitioners from these fields to submit position papers (2--4 pages) or short papers (up to 6 pages) in CHI Extended Abstracts format. Submissions may present a design case, a study, a method or tool critique, or a research vision; each should name a spatial-experience concern and a question another community could help answer. An implemented AI system is not required. Submissions should be prepared as non-anonymized PDFs. The deadline for submission is February 11, 2027 (midnight AoE). Notification of acceptance will be sent by February 26, 2027. For more information and updates, please visit the workshop website: \url{https://human-spatial-experience.github.io/}

\bibliographystyle{ACM-Reference-Format}
\bibliography{workshop}

\end{document}